# Hash-Gated One-Time Memories and Publicly Verifiable Quantum Money without Trusted Hardware

Fabrizio Romano Genovese[1]

[1] onetimelabs Inc.

**Abstract.** Conjugate-coding one-time memories (OTMs) give the most hardware-frugal public-key quantum money known. The holder only has to prepare and measure single qubits in two bases, which is what QKD equipment already does. Besides practical availability of quantum memories, the weak point from a theoretical standpoint is the gate that decides whether an opening is legitimate: so far, that gate has been a piece of trusted silicon shipped alongside every banknote.

In this work we define **hash-gated OTMs**, where the gate is a published pair of salted iterated hashes plus a secret basis assignment drawn from a public candidate set of size $\tau$. Opening becomes a classical computation anyone can perform and, crucially, anyone can check. This removes the dependency on trusted hardware; the price to pay is an explicit bounded-coherence assumption: an adversary who can evaluate the gate coherently breaks the scheme by gentle measurement. This makes our scheme practical only against noisy, not fully fault tolerant quantum computers, a fact we openly acknowledge.

## 1 Introduction

Quantum money is cash without a ledger. A banknote is a quantum state that cannot be copied [1], so nobody needs to keep a list of who owns what. Payment is offline, peer-to-peer and private. Wiesner had the idea first [2], but only the mint could check the validity of his notes. Public verification came later [3–5], and it came with a caveat attached: the person holding the note must run a fault-tolerant quantum computer. Nobody has one.

There is a cheaper route. Combine conjugate coding with a **one-time memory** [6–8]. A one-time memory, or OTM, stores two strings $s^0, s^1$ and releases exactly one; asking for one destroys the other. Given OTMs, a banknote is a bundle of them holding hash preimages, verification is a random spot check, and transfer means copying the classical data and handing over the qubits. The holder never runs a quantum circuit: it prepares, sends stores and measures single qubits in two bases, which is what commodity QKD equipment already does [9, 10].

The elephant in the room is that one-time memories are impossible. Neither classical cryptography nor quantum physics gives you one for free [11, 12], so every construction buys one with an assumption. In the scheme we start from [13] that assumption is **trusted hardware**: every OTM ships with a tamper-resistant token holding the secret and both strings, and the receiver measures, shows the token its outcomes, and gets back the matching string.

In this work, we want to get rid of the hardware token altogether.

## 1.1 The idea

An OTM occupies $2\lambda$ qubit positions. Half carry the string $s^0$ in the $X$ basis, half carry $s^1$ in the $Z$ basis. Which half is which is the secret. Someone who knows the split reads either string at will and the memory is not one-time at all; someone who does not must measure everything in a single basis, which reads one string correctly and randomises the other.

Together with the qubits, the OTM comes with a list of $\tau$ different splits that anyone can regenerate from a published seed. The split used to encode $s^0, s^1$ is an index $w \in [\tau]$ we call the **witness**, which is kept secret. The gate is a pair of published hashes, $y^b = H^\nu\big(w \parallel \sigma \parallel s^b\big)$, where $H^\nu$ is $H$ iterated $\nu$ times and $\sigma$ is some salt. Opening is then an ordinary classical computation: measure every qubit in one basis, then try each candidate split against the published hash; the one that matches is the answer. Clearly, anyone can afterwards check that a claimed opening was legitimate.

Something still has to give. An adversary who can evaluate $H^\nu$ **coherently** recovers $w$ by gentle measurement [14, 15], leaves the register almost undisturbed, and reads both strings. Our defence is that such a measurement must run $\nu$ hash evaluations back to back inside one coherent computation, and we pick $\nu$ so that this depth exceeds any coherence budget a real device has. We have traded a hardware assumption for a physics one, and we state exactly what it costs.

## 1.2 Contributions

1. **A tight residual-entropy bound, and the $\lambda$ it forces** (Section 4). Over **all** single-qubit POVMs the work factor for extracting both strings is $2^{\lambda \log_2(4/3)}$, attained by the Breidbart measurement (Lemma 6). So $\lambda \geq 309$ for 128 bits of security. We prove that no hybrid of guessing the split and Breitbart measuring beats the two pure strategies (Proposition 3).
2. **A depth-bounded double-extraction theorem** (Theorem 1), pricing the $\nu$ layer by the post-quantum sequentiality of iterated hashing [16, 17] and the parallel-Grover bound. We state the fault-tolerant attack that breaks the scheme explicitly, because the depth it needs **is** the rule that sets $\nu$.
3. **Amplification at the banknote level** (Theorem 2). A single hash-gated OTM is only $1/\tau$-good, and $1/\tau$ cannot be made negligible, since honest opening costs $O(\tau\nu)$ hashes. Still, we prove that, at the banknote level, double spending succeeds with probability at most $(1/2 + 1/2\tau)^{2\xi}$, negligible in $\xi$ whatever $\tau$ is.

4. **An inflation attack on the prior scheme, and its repair** (Proposition 4, Proposition 5). Because [13] signs each hash separately and preimages are classical and copyable, an adversary holding two banknotes can build new valid ones via mix and match. This was an easy mistake to fix by considering one signature for the whole bundle.
5. **A multi-bit signing protocol** (Section 6), letting one bill sign an $n$-bit digest where [13] needs $n$ bills, with the grinding analysis its adaptive openings require (Lemma 7); noise tolerance via secure sketches, with a hard $8.37\%$ error ceiling (Proposition 7); and a lower bound (Proposition 6) showing our slot is within one qubit of optimal, so sub-linear resource scaling — another open problem of [13] — is unreachable in this family.

### 1.3 What we do not claim

A fault-tolerant adversary **breaks** this scheme, as it can run circuits of arbitrary depth and so can coherently evaluate any concatenation of hashes. That is by design and stated in the open. Nor are we the first to build hardware-free OTMs from conjugate coding, see e.g. Liu's isolated-qubits model [6, 18, 19], and other depth-bounded constructions exist [20, 21]. Our claim is narrower: this is the first conjugate-coding OTM whose opening is publicly verifiable by a purely classical check, and the first carrying a complete signature-capable banknote at NISQ-level requirements (Section 8).

### 1.4 AI usage

We shamelessly used AI to produce more palatable prose. All ideas and proofs are human.

## 2 Preliminaries

$[n] = \{1, ..., n\}$; $x \leftarrow S$ is a uniform draw from a finite set $S$; $h(p) = -p \log p - (1 - p) \log(1 - p)$ is the binary entropy; logarithms are always base 2. An OTM carries $2\lambda$ qubits, and $d_H$ is the circuit depth of one evaluation of the hash function $H$. Table 1 fixes the symbols, unifying the notation of the works we build on. A dagger (†) on a statement means its proof is in the appendix.

**Conjugate coding.** We use the $Z$ basis $\{|0\rangle, |1\rangle\}$ and the $X$ basis $\{|+\rangle, |-\rangle\}$, which are mutually unbiased: measure an eigenstate of one in the other and you get a uniform bit and destroy the state. Encoding a bit as an eigenstate of a **secret** basis is Wiesner's conjugate coding [2]. Every state here is a product of single qubits drawn from $\{|0\rangle, |1\rangle, |+\rangle, |-\rangle\}$, so a banknote is never entangled at rest: storing one means $N$ independent single-qubit memories, and transfer is teleportation-compatible.

**Table 1.** Notation; the value column gives the setting of Table 2.

| | | | | | |
|---|---|---|---|---|---|
| $\lambda$ | secret length per branch | 309 | $n$ | signing digest length | 128 |
| $\tau$ | candidate splits in $P$ | $2^{12}$ | $\kappa$ | target security level | 128 |
| $\nu$ | hash depth of the gate $H^{\nu}$ | $2^{16}$ | $h$ | output length of $H$ | 256 |
| $\zeta$ | OTMs per banknote | 212–648 | $D, W$ | adversary depth, width | — |
| $\xi$ | OTMs opened per verification | 21–65 | $q, d$ | oracle queries, query depth | — |

**Oracles and adversaries.** $H : \{0,1\}^* \to \{0,1\}^h$ is a random oracle with quantum superposition access (the QROM [22]), and $H^\nu$ is its $\nu$-fold iteration. $\hat{H} : \{0,1\}^* \to \{0,1\}^n$ is an independent hash used for signing. The mint holds a post-quantum signature scheme and signs classical data only.

**Definition 1 ($(D, W, q)$-adversary).** A quantum algorithm whose coherent computation is performed by circuits of depth $\leq D$ and width $\leq W$, interleaved with unbounded classical computation, making $\leq q$ queries to $H$. Its **query depth** is the largest number of query layers on a coherent path, $d \leq \lfloor D/d_H \rfloor$. Between coherent segments any quantum register is measured or decoheres.

This is the $\mathsf{QNC}^d$-style model of depth-bounded quantum cryptography [20, 21, 23], with the parallel-query refinement of [16, 24]; its physical content is a coherence-time budget (Remark 2). We take two bounds from the literature:

**Lemma 1 (parallel Grover optimality [24–26]).** *Let $f : [\tau] \to \{0,1\}$ have a unique marked input. Any quantum algorithm making $d$ layers of at most $W$ parallel queries to $f$ finds it with probability $O(d^2 W/\tau)$.*

The second bound says that iterated hashing is sequential **even quantumly**. It is the compressed-oracle [27] analogue, due to [16] and independently [17], of the classical bound of [28].

**Lemma 2 (quantum sequentiality of iterated hashing [16]).** *Call $(x_0, ..., x_k)$ a $k$-chain if $x_i = H(x_{i-1})$ for all $i$. Any quantum oracle algorithm making at most $d$ layers of at most $W$ parallel queries to $H$ outputs a $(d+1)$-chain with probability $O(d^3 W^3 2^{-h})$.*

**Corollary 1.** *For $\nu > d$, a $(D, W, q)$-adversary of query depth $d$ outputs $H^\nu(x)$, for any $x$ of its own choosing, with probability $O(d^3 W^3 2^{-h})$. †*

This restriction is on what the adversary can do **coherently**. Evaluating $H^\nu$ classically costs $\nu$ sequential queries and is completely unrestricted, which is why honest opening stays cheap.

**One-time memories.** The ideal functionality $\mathcal{F}_{\mathsf{OTM}}$ [7, 11] stores $(s^0, s^1)$ and, on input $b$, returns $s^b$ and erases the instance (Section A). Realising it with a simulator is what [13] assumes, and it is stronger than anything hardware-free can offer. We achieve a quantitative relaxation.

**Definition 2 ($\varepsilon$-one-time-ness).** A one-time memory is $\varepsilon$-one-time against a class $\mathfrak{A}$ of adversaries if for every $A \in \mathfrak{A}$, given the public data of a freshly generated instance on uniform $s^0, s^1 \leftarrow \{0,1\}^\lambda$ together with its quantum register, $\Pr[A \to (s^0, s^1)] \leq \varepsilon$.

## 3 Hash-gated one-time memories

We now make the idea of the introduction precise.

**Definition 3 (split set).** Fix $\lambda, \tau$ and let $H$ be the random oracle of Section 2. For $\text{seed} \in \{0,1\}^h$ and $k \in [\tau]$, the $k$-th **candidate block** $S_k = \mathsf{Split}(\text{seed}, k)$ is the $\lambda$-element subset of $[2\lambda]$ obtained by drawing $\lambda$ positions without replacement, the $r$-th draw indexed by $H(\text{seed} \parallel k \parallel r)$ reduced modulo the number of positions still available (Section B spells the sampler out). The **split set** of the seed is the list of all $\tau$ candidates, $P(\text{seed}) := (S_1, ..., S_\tau)$.

Notice how any block $S_i$ in the previous definition defines a partition on $[2\lambda]$, as $S_i$ fully determines its complement $\overline{S_i} := [2\lambda] \setminus S_i$. Both $|S_i| = |\overline{S_i} = \lambda$. We set the convention of reading both blocks in increasing order of position.

Each $S_k$ is a uniform $\lambda$-subset of $[2\lambda]$, up to a modular bias $O(\lambda 2^{-h})$ absorbed into the random-oracle terms throughout, and distinct $k$ give independent draws. Note what $P$ does not depend on anything secret: seed and $\tau$ are published, so anyone can recompute the list. Deriving it from a seed rather than transmitting it saves most of the classical payload — an explicit candidate set costs some 64 KiB at $\tau = 2^{10}$, against 32 bytes for a seed — and converts a **design constraint**, that candidate blocks be far apart, into a **concentration statement**, proved as Lemma 5.

**Construction 1 (hash-gated OTM).** Parameters $\lambda, \tau, \nu$. Bits are encoded as $0 \mapsto |+\rangle$, $1 \mapsto |-\rangle$ in the $X$ basis and $0 \mapsto |0\rangle$, $1 \mapsto |1\rangle$ in the $Z$ basis.

**Generate**$(s^0, s^1)$, $s^0, s^1 \in \{0,1\}^\lambda$:

1. Sample $\text{seed} \leftarrow \{0,1\}^h$ and a salt $\sigma \leftarrow \{0,1\}^h$; set $P = P(\text{seed})$ as in Definition 3.
2. Sample the witness $w \leftarrow [\tau]$ and write $S := S_w$ for the chosen block, $\overline{S} = [2\lambda] \setminus S$ for its complement.
3. Prepare $2\lambda$ single qubits indexed by $[2\lambda]$. Writing $S = \{i_1 < ... < i_\lambda\}$ and $\overline{S} = \{j_1 < ... < j_\lambda\}$, position $i_r$ carries the $r$-th bit of $s^0$ as an $X$-eigenstate, and position $j_r$ the $r$-th bit of $s^1$ as a $Z$-eigenstate.
4. Publish $\mathsf{OTM} = (\text{seed}, \sigma, y^0, y^1)$ with $y^b := H^\nu(w \parallel \sigma \parallel s^b)$, together with the $2\lambda$ qubits (the **register**).

**Open**$(\mathsf{OTM}, b)$:

1. Measure **every** qubit in the $X$ basis if $b = 0$, in the $Z$ basis if $b = 1$; call the $2\lambda$-bit outcome $t$. The block encoding $s^b$ is now recorded exactly; the other block has been randomised.
2. For $k = 1, ..., \tau$: set $u_k := t|_{S_k}$ if $b = 0$, else $u_k := t|_{\overline{S_k}}$, where $t|_A$ restricts $t$ to the positions of $A$ in increasing order. If $H^\nu(k \parallel \sigma \parallel u_k) = y^b$, output $(u_k, k)$ and stop. Output $\perp$ if no $k$ matches.

**Check**$(\mathsf{OTM}, b, s, k)$: accept iff $H^\nu(k \parallel \sigma \parallel s) = y^b$.

Notice that $\mathsf{Open}$ returns the matching index $k$, so we can define, for a spent OTM, the canonical form, $\overline{\mathsf{OTM}} = (\text{seed}, \sigma, y^0, y^1, b, s, k)$. Publishing $k$ once the instance is spent is harmless, as and the register is gone after measurement and the unread secret encoding has been reduced to noise, and it buys speed: verifying somebody else's opening drops from $O(\tau\nu)$ hashes to exactly $\nu$. That matters in a quantum banknote, where every holder re-checks every slot ever opened.

**Proposition 1 (correctness).** *Noiselessly, $\mathsf{Open}(\mathsf{OTM}, b)$ returns $(s^b, w)$ except with probability $\tau 2^{-h}$, using at most $\tau$ evaluations of $H^\nu$ and $(\tau + 1)/2$ in expectation. †*

The $\tau$ candidate evaluations are independent of each other. So the honest reader's **work** is $O(\tau\nu)$, but its **critical path**[2] is only $\nu$ sequential hashes (Section 7).

**Proposition 2 (public verifiability).** *Given only $(\text{seed}, \sigma, y^0, y^1)$ and a claimed opening $(b, s, k)$, any party — with no quantum capability and no secret — decides in $\nu$ hash evaluations whether the opening is legitimate, and accepts an illegitimate one with probability $O(q^2 2^{-h})$ for $q$ oracle queries. †*

This is the property the TEE-gated construction cannot offer: there the token's verdict goes to the holder, and a third party looking at a spent OTM cannot confirm that the released string is the one the token would have released. That gap is why [13] has to sign each hash separately and, as Section 5 shows, is exactly what makes its banknote inflatable. Table 3 in Section A summarises the differences.

## 4 Security of the hash-gated OTM

The argument has four steps, one per subsection, and Theorem 1 assembles them. Every proof in this section is in Section D.

### 4.1 What the register gives away

**Lemma 3 (no free information).** *Fix any $w \in [\tau]$. Averaged over uniform $s^0, s^1 \leftarrow \{0,1\}^\lambda$, the register of Construction 1 is maximally mixed on $(\mathbb{C}^2)^{\otimes 2\lambda}$, independently of $w$. Consequently, conditioned on the adversary never querying $H$ on the chain of $y^0$ or $y^1$, its entire view is independent of $w$. †*

So the only route to $w$ runs through the oracle: the adversary must produce a candidate string and index and ask. Producing the string means measuring, and measuring is irreversible. That is the tension the construction exploits. A wrong split, moreover, loses **both** strings, not one.

**Lemma 4 (exact-split necessity).** *Suppose the adversary measures position $i$ in the $X$ basis for $i \in T$ and in $Z$ otherwise, for fixed $T \subseteq [2\lambda]$. The record*

[2] In parallel computing, critical path denotes the longest chain of computations that must run sequentially.

*determines all of $s^0$ iff $S_w \subseteq T$ and all of $s^1$ iff $T \subseteq S_w$; as $|T| = |S_w| = \lambda$ for $T \in P$, it determines both iff $T = S_w$. If $T$ is chosen independently of $w$ this occurs with probability at most $1/\tau$. †*

Near misses have to be useless too. Because $P$ comes from a seed rather than from a designer, this is a concentration statement rather than a design constraint.

**Lemma 5 (split separation).** *Let $S_1, ..., S_\tau$ be independent uniform $\lambda$-subsets of $[2\lambda]$. Except with probability $2^{-c}$,*

$$d_{\min} := \min_{j \neq k} |S_j \setminus S_k| \geq \frac{\lambda}{2} - \sqrt{(c + 2\log_2 \tau)(\ln 2)\lambda/2}, \tag{1}$$

*which is $77.0$ at $\lambda = 309$, $\tau = 2^{12}$, $c = 32$. †*

## 4.2 How much work is left after the best measurement

Suppose the adversary never commits to a split at all. It measures every qubit with some cleverer single-qubit POVM and tries to reconstruct both strings by list decoding against the two published hashes. To estimate bits of security, it matters a great deal **which** entropy one bounds. The adversary has two independent checking oracles, so it can search the branches separately with list sizes $T_0$ and $T_1$, and its figure of merit is hash queries per success, $W_{\mathrm{f}} := \min_{T_0,T_1}(T_0 + T_1)/(P_0(T_0)P_1(T_1))$, where $P_b(T_b)$ is the probability that a list of size $T_b$ contains $s^b$. A naive approach here would be sizing $\lambda$ by residual Shannon entropy: part (1) of Lemma 6 below leaves the adversary at least half a bit of uncertainty per qubit, so its typical set has size $2^{\lambda/2}$ and $\lambda = 2\kappa$, where $\kappa$ is bits of security, looks sufficient. But Shannon entropy prices **compression**, not **guessing**: nothing forces the adversary to enumerate the typical set uniformly, and querying candidates in decreasing order of likelihood puts far more success probability per query into the head of the list than the typical-set average suggests. The quantity that prices list attacks is Rényi entropy of order 2, and per qubit it is strictly smaller, namely 0.83 bits rather than 1, by part (2).

**Lemma 6 (residual work factor).** *Write $H_2^Z, H_2^X$ for the Arimoto conditional Rényi entropies of order $2$ of a single encoded bit given the measurement outcome. Then over every single-qubit POVM:*

1. *$H^Z + H^X \geq 1$ in **Shannon** entropy, with equality iff every element is proportional to a $Z$- or $X$-eigenprojector;*
2. *$H_2^Z + H_2^X \geq 2\log_2(4/3) = 0.830075...$, attained by the projective **Breidbart** measurement along $\cos(\pi/8)|0\rangle + \sin(\pi/8)|1\rangle$ and its complement;*
3. *hence, for an adversary confined to single-qubit measurements, $W_{\mathrm{f}} \geq 2(4/3)^\lambda$, tightly: Breidbart with list decoding at radius $\delta^* = \varepsilon^2/(\varepsilon^2 + q^2)$, $\varepsilon = \sin^2(\pi/8)$, $q = 1 - \varepsilon$, attains exponent $\log_2(4/3)$ exactly.*

Section C proves this; part (1) is the qubit case of Hall's information exclusion principle [29], reproved there in sharper self-contained form. The gap between (1) and (2) is the whole point. The chord bound $H^Z + H^X \geq 1$ really is true for every POVM in Shannon entropy; in the measure the security argument actually needs, it is false, with a simple projective measurement as counterexample.

**Corollary 2.** *For $\kappa$ bits against a single-qubit-measuring adversary, $\lambda \geq \kappa/\log_2(4/3) = 2.4094...\kappa$, so $\lambda \geq 309$ at $\kappa = 128$ bits of security.*

**Remark 1. Collective measurements.** Part (2) is proved over single-qubit POVMs, and measured Rényi entropies of order $\alpha \neq \infty$ are not known to be additive under coherent multi-qubit measurement, so a collective **list** attack is not excluded and $\lambda = 309$ is **necessary** rather than provably sufficient against one. The single-guess criterion is collective-proof, since $H_{\min}$ is additive on tensor products of cq-states [30]; it gives $2^{-0.4569\lambda}$, below $2^{-128}$ already at $\lambda = 281$. The residual risk is confined to collective list attacks, and can only push $\lambda$ up.

### 4.3 Guessing and measuring cannot be mixed

The obvious next attack is to interpolate between the two: guess the split on part of the register and measure the rest at Breidbart. It does not work.

**Proposition 3 (endpoint optimality).** *Consider the hybrid that fixes $S_g \in P$ and $M \subseteq [2\lambda]$ with $|M| = m$, measures each position of $M$ projectively in the basis $S_g$ prescribes, and measures outside $M$ at Breidbart. Let $\Phi(m) = \mathbb{E}_w[W_{\mathrm{f}}^{-1}]$ for uniform $w$. Then, up to the $O(\tau 2^{-d_{\min}})$ correction of Lemma 5,*

$$\Phi(m) \leq \max\{1/\tau, \cos^{2m}(\pi/8)\} \cdot (4/3)^{-(\lambda - m/2)}, \tag{2}$$

*whose maximum over $m \in [0, 2\lambda]$ is attained only at the endpoints $m = 0$, value $(4/3)^{-\lambda}$, and $m = 2\lambda$, value $1/\tau$. Every intermediate $m$ is strictly worse for the adversary than both. †*

The reason is one number: $\cos^2(\pi/8)\sqrt{4/3} = 0.985598 < 1$. Convert a position from Breidbart to a coin-flip guess and you buy a factor $\sqrt{4/3}$ in decoding work but pay a factor $\cos^2(\pi/8)$ in the probability the guess is right. The second effect wins every time, and that is what licenses treating the two pure strategies separately in Theorem 1.

### 4.4 The main theorem

**Theorem 1 (depth-bounded double extraction).** *Model $H$ as a random oracle with $h$-bit output. Let $A$ be a $(D, W, q)$-adversary (Definition 1) accessing the register only through single-qubit POVMs, with query depth $d \leq \lfloor D/d_H \rfloor$. Then Construction 1 is $\varepsilon$-one-time against $A$ with*

$$\varepsilon \leq \frac{1 + \Gamma}{\tau} + q(4/3)^{-\lambda} + O\left(d^3 W^3 2^{-h}\right) + \tau 2^{-d_{\min}}, \quad \Gamma = O\left(\lfloor d/\nu \rfloor^2 W\right). \tag{3}$$

*In particular, if the coherence budget satisfies $\nu d_H > D$ then $\Gamma = 0$. †*

The four terms are, in order: an exact split guess (Lemma 4); a measure-then-search attack, bounded by Proposition 3 and part (3) of Lemma 6; a **coherent** search for $w$, costing $\nu$ sequential oracle layers per candidate and so priced by Corollary 1 when $d < \nu$ and Lemma 1 otherwise; and the near-miss correction of Lemma 5.

**Remark 2. The attack that breaks this, and how $\nu$ is set.** A fault-tolerant adversary defeats Construction 1 outright: it runs the coherent search to completion, learning $w$ with negligible disturbance in $\tau$ coherent evaluations of $H^\nu$ — or $O(\sqrt{\tau})$, with amplitude amplification: starting from the uniform superposition over candidates, which has overlap $1/\sqrt{\tau}$ with the unknown $|w\rangle$, each Grover iteration evaluates $H^\nu$ once coherently to phase-flip the matching candidate and then reflects about the superposition, a rotation toward $|w\rangle$ by $\approx 2/\sqrt{\tau}$; after $(\pi/4)\sqrt{\tau}$ iterations, measuring the index register yields $w$ with probability near 1 — then measures each position in its correct basis. This attack lives in the $\Gamma > 0$ regime of Theorem 1: each **complete** coherent evaluation of $H^\nu$ the depth budget admits is one Grover iteration, the success amplitude grows linearly in their number $\lfloor d/\nu \rfloor$ and the probability quadratically, which is exactly the shape of $\Gamma = O(\lfloor d/\nu \rfloor^2 W)$. At $d \approx \nu\sqrt{\tau}$ this gives $\Gamma = \Theta(\tau)$, the leading term $(1 + \Gamma)/\tau$ reaches $\Theta(1)$, and the bound is (correctly) vacuous. This is the assumption, not a hole in a proof, and the rule it dictates is $\nu > D/d_H$: it denies the adversary even one complete evaluation, forcing $\Gamma = 0$. With SHA-256 as $H$, reversible-circuit estimates put $d_H$ at $10^3$ to $10^4$ gate layers, so $\nu = 2^{16}$ demands coherent depth beyond $6 \times 10^7$ layers to attack — orders of magnitude past any announced device — while costing an honest reader 6.6 ms of critical path.

**Remark 3. $1/\tau$ is not negligible, and composition is not free.** Honest opening costs $O(\tau\nu)$ hashes, so $\tau$ cannot reach $2^{128}$ and Theorem 1's leading term is $1/\tau$: taken alone, Construction 1 is **not** a cryptographically secure OTM. Negligibility comes back at the banknote level (Theorem 2) with $\tau \in [2^{10}, 2^{16}]$. Nor does Definition 2 compose by itself; in a banknote all $\zeta$ instances have independent seeds, salts and witnesses, and by Lemma 3 the register of instance $b$ is maximally mixed given everything outside it, which licenses the product form used there.

## 5 Quantum bills from hash-gated OTMs

A banknote is $\zeta$ independent hash-gated OTMs plus one mint signature. Verification is a spot check: the receiver challenges $\xi$ live OTMs on branches of its own choosing and keeps the rest, and transfer copies the classical part and moves the quantum part. That architecture is from [13]; what changes is the OTM underneath, one detail of the mint's signature, and — the OTM no longer being simulation-secure — the entire security analysis.

First of all, let's address a security flaw of [13]. There, the mint signs each published hash on its own, with no serial number and no signed statement of how many slots a note has. We prove this is not safe.

**Proposition 4 (mix-and-match inflation).** *Let a mint issue banknotes as in [13], with $\zeta$ slots, parameter $\xi$, and one signature per published hash. An* *adversary holding two genuine banknotes can produce $\lfloor \zeta/\xi \rfloor$ banknotes that all pass verification. †*

The attack needs **two** notes, because one note cannot supply both a live slot and a preimage at the same index. It is an attack on the classical envelope rather than on the OTM, and it applies verbatim to the TEE-gated scheme. The repair is a single signature.

**Proposition 5 (bundle binding).** *If the mint issues one signature $\Sigma = \sigma_{\mathsf{mint}}\Big(\text{serial} \parallel \zeta \parallel \big((\text{seed}_b, \sigma_b, y_b^0, y_b^1)\big)_{b \in [\zeta]}\Big)$ over the whole classical payload, and verification recomputes the payload from the presented note and checks $\Sigma$ against it, then every slot of an accepted note comes from one and the same issued note. †*

The serial number is not itself the fix, since two offline receivers cannot compare serials. It lets the mint spot duplication at redemption, and it costs nothing. Signing $\zeta$ prevents a related truncation game.

**Construction 2 (quantum bill).** Params $\lambda, \tau, \nu$ per OTM, $\zeta$ slots, $\xi < \zeta$.

**Mint.** Draw a fresh serial; for $b \in [\zeta]$ draw $s_b^0, s_b^1 \leftarrow \{0,1\}^\lambda$ and run $\mathsf{Generate}$ of Construction 1; sign the bundle $\Sigma$ as in Proposition 5. The fresh bill is $(\Sigma, \text{serial}, \zeta, \mathcal{J} = [\zeta], \mathcal{K} = \varnothing, ...)$ with $\mathcal{J}$ the live slots (registers attached) and $\mathcal{K}$ the spent ones (canonical openings attached).

**Verify**, by a receiver $V$. Check that $\mathcal{J}$ and $\mathcal{K}$ partition $[\zeta]$, that exactly $|\mathcal{J}|$ registers of $2\lambda$ qubits and exactly $|\mathcal{K}|$ openings are present, and that $|\mathcal{J}| \geq \xi$; otherwise reject. Recompute the payload and check $\Sigma$ under the mint's key. Run $\mathsf{Check}$ on every presented opening, at $\nu$ hashes each. Then draw a uniform $\mathcal{L} \subseteq \mathcal{J}$ with $|\mathcal{L}| = \xi$ and, for each $\ell \in \mathcal{L}$, a uniform branch $b_\ell$; run $\mathsf{Open}(\mathsf{OTM}_\ell, b_\ell)$ and reject unless it matches **the hash $\boldsymbol{y_\ell^{b_\ell}}$ of the branch $\boldsymbol{V}$ itself chose**. Output the bill with $\mathcal{J}' = \mathcal{J} \setminus \mathcal{L}$ and $\mathcal{K}' = \mathcal{K} \cup \mathcal{L}$.

**Transfer.** Copy all classical data; move the $|\mathcal{J}|$ registers.

**Theorem 2 (no double-spending).** *Let each of the $\zeta$ OTMs of a bill be $\varepsilon$-one-time (Definition 2) — by Theorem 1, $\varepsilon = 1/\tau + \mathsf{negl}$ — with independent seeds, salts and witnesses. Let $A$ receive one bill and output two bills submitted to receivers verifying independently with parameter $\xi$. Then*

$$\Pr[\text{both accepted}] \leq \left(\frac{1}{2} + \frac{\varepsilon}{2}\right)^{2\xi} + \zeta\varepsilon_H, \tag{4}$$

*with $\varepsilon_H = O\big(q^2 2^{-h}\big)$ bounding preimage finding for $H^\nu$. The bound is negligible in $\xi$ **whatever** $\tau$ is. †*

What makes the scheme work without hardware is where the adversary's optimum sits. By Proposition 5 both bills carry the same signed payload, so slots are comparable across them, and every slot is either kept genuine for one receiver or opened by $A$ and re-prepared as a fake. A fake passes a uniform branch challenge with probability $p = 1/2 + \varepsilon/2$; a genuine slot is a guaranteed failure for the **other** receiver, since neither register nor preimage can be presented there. The two effects cancel exactly, so the best strategy is to open and fake everything, which the spot check prices at $p$ per challenge. Exhaustive search over the adversary's three slot classes, for a range of $(\zeta, \xi, \tau)$, matches the closed form to eight digits.

**Remark 4. What removing the hardware cost.** With a simulation-secure OTM the same argument gives $2^{-2\xi}$ [13], because a slot the adversary does not hold cannot be answered at all; here it can, with probability $1/2$. At $\tau = 2^{12}$ our bound is $2^{-1.9993\xi}$ against $2^{-2\xi}$, so reaching $2^{-128}$ needs $\xi = 65$ instead of 64 — one extra slot. At the banknote level the hardware assumption was buying almost nothing. Note also where $\varepsilon$ appears: as a perturbation of the constant $1/2$, while the exponent is $2\xi$. Since honest verification costs $\xi\tau\nu/2$ hashes, this is the right place for security to live; $\xi$ is cheap and $\tau$ is expensive.

A bill therefore supports $\lfloor \zeta/\xi \rfloor$ verification hops, or $\lfloor (\zeta - n)/\xi \rfloor$ if it must still sign an $n$-bit digest afterwards (Section 6).

## 6 Signing with a bill

A bill that can sign is a quantum token for digital signatures [31]: signing consumes the token's signing power, and the signature checks against the mint's public key alone. [13] gets a **single-bit** token and signs an $n$-bit message with $n$ tokens — that is, $n$ bills. The protocol below lets one bill sign an $n$-bit digest, a factor-$n$ saving, at the cost of an adaptivity problem we then close. The idea is Lamport's [32], the two OTM branches playing the part of a key pair and the challenge derived Fiat–Shamir style from the message **and** the bill's own opened material.

**Construction 3 (signing).** Let $\hat{H} : \{0,1\}^* \to \{0,1\}^n$ be independent of $H$, $n \leq \zeta$. Given a bill with live set $\mathcal{J}$ and spent set $\mathcal{K}$:

**Sign**$(m)$:

1. If $|\mathcal{J}| < n$, abort: the bill can no longer sign.
2. If $|\mathcal{J}| > n$, open $|\mathcal{J}| - n$ slots of $\mathcal{J}$, chosen uniformly at random, each on a uniform branch, moving them to $\mathcal{K}$. Now $|\mathcal{J}| = n$; write $\mathcal{J} = \{j_1 < \ldots < j_n\}$.
3. Compute

   $$c := \hat{H}\Big(\text{serial} \parallel \zeta \parallel \mathcal{J} \parallel ((k, b_k, s_k))_{k \in \mathcal{K}} \parallel \hat{H}(m)\Big) \in \{0,1\}^n, \tag{5}$$

   the openings listed in increasing order of $k$.
4. For $r = 1, \ldots, n$, open $\mathsf{OTM}_{j_r}$ on branch $c_r$, the **$r$-th** bit of $c$.
5. Output $\Sigma_m = (\text{the fully opened bill}, \mathcal{J})$.

**SigVerify**$(m, \Sigma_m)$: check the bundle signature, well-formedness and every opening; check $|\mathcal{J}| = n$ and that $\mathcal{J}, \mathcal{K}$ partition $[\zeta]$; recompute $c$; accept iff slot $j_r$ is opened on branch $c_r$ for every $r$.

Notice how the signer has real freedom here. It chooses **which** surplus slots to open and, through the branches, **what values** they reveal, and those values feed the challenge. A cheating signer might try to steer $c$ toward a pattern whose preimages it already holds.

**Lemma 7 (surplus openings do not help).** *Model $\hat{H}$ as a random oracle. In any strategy where the signer chooses the surplus set and its branches adaptively, in any order and with any classical post-processing, the number of distinct challenge values the signer can **evaluate** is at most its number of queries to $\hat{H}$. †*

Lemma 7 reduces grinding to a plain query bound. What is left is the Lamport argument, where the adversary may hold **both** branches of a few slots.

**Theorem 3 (signature unforgeability).** *Let $\hat{H}$ be a random oracle with $n$-bit output and each slot be $\varepsilon$-one-time. Let $A$ receive one bill, obtain a signature on a message of its choice, and output $(m', \Sigma')$ with $m'$ different. Then for a classical adversary making $q$ queries to $\hat{H}$,*

$$\Pr[\mathsf{SigVerify}(m', \Sigma') = \text{accept}] \leq q2^{-n}(1+\varepsilon)^{\zeta} + \zeta\varepsilon_H, \tag{6}$$

*and for a $(D, W, q)$-adversary the factor $q$ becomes $O(d^2W)$ by Lemma 1. At $\tau = 2^{12}$, $\zeta = 648$ the factor $(1+\varepsilon)^{\zeta}$ costs $0.23$ bits. †*

Grinding is therefore $2^{\Theta(n)}$-hard and adaptive surplus choice buys nothing beyond the query count, because the challenge preimage is built from values the signer cannot predict before revealing them.

**Remark 5. Budgeting.** Signing slots cannot be reserved outside the sampling pool: were a subset of $[\zeta]$ off-limits to the spot check, a double-spender would put its fabricated slots there. The budget is therefore **additive**, $\zeta \geq \xi \cdot (\text{hops}) + n$. Nor can the $n$ slots be compressed by hash chaining as WOTS does [33], which assumes the signer cannot invert the chain, as ours **holds** the chain's start value once it opens the slot.

## 7 Parameters and cost

Every number below is recomputed from first principles by a short script listed in Section F.1; Table 6 indexes each quantity against its derivation. $\lambda = 309$ is fixed by Corollary 2 and nothing else touches it. For $\xi$, Theorem 2 gives $\xi \geq \kappa_{\text{forge}}/(2\log_2(1/p))$ with $p = 1/2 + 1/2\tau$. We treat $\kappa_{\text{forge}}$ as a **separate** knob from $\kappa$, deliberately: forging one banknote is an economic act with a bounded payoff, while breaking $\lambda$ exposes every note ever issued. Conflating the two is the main reason parameter sets for schemes of this kind look unaffordable.

$\tau$ is the interesting one: it enters security only as the perturbation $\varepsilon = 1/\tau$ in Theorem 2 and the factor $(1+\varepsilon)^{\zeta}$ in Theorem 3, but enters cost linearly. At $\tau = 2^{12}$, $\zeta = 648$ the signature loss is 0.23 bits and the spot-check loss under one slot, so pushing $\tau$ higher buys nothing. Finally $\nu > D/d_H$ by Remark 2, and $\zeta = \xi \cdot (\text{hops}) + n$ additively, with $n = 128$.

**Table 2.** Concrete parameter sets. $\lambda = 309$, $n = 128$, $h = 256$, $\nu = 2^{16}$, $\tau = 2^{12}$; “hops” counts verification transfers survived while remaining able to sign. Cost is per hop: $\xi\tau\nu/2$ hash evaluations, embarrassingly parallel across slots and candidates, so the critical path is $\nu$ sequential hashes (6.6 ms). GPU figures assume $10^{10}$ SHA-256/s.

| set | $\kappa_{\text{forge}}$ | $\xi$ | hops | $\zeta$ | qubits $Q$ | classical | hashes/hop | GPU |
|---|---|---|---|---|---|---|---|---|
| retail | $2^{-40}$ | 21 | 4 | 212 | 131,016 | 26.6 KiB | $2.8 \cdot 10^9$ | 0.28 s |
| standard | $2^{-64}$ | 33 | 4 | 260 | 160,680 | 32.6 KiB | $4.4 \cdot 10^9$ | 0.44 s |
| high | $2^{-128}$ | 65 | 4 | 388 | 239,784 | 48.6 KiB | $8.7 \cdot 10^9$ | 0.87 s |
| high, 8 hops | $2^{-128}$ | 65 | 8 | 648 | 400,464 | 81.1 KiB | $8.7 \cdot 10^9$ | 0.87 s |

For calibration: [13] as written uses 131,072 qubits at $\lambda = 256$, $\zeta = 256$, but by Corollary 2 that configuration delivers $2^{109.5}$, not $2^{128}$; repaired to $\lambda = 309$ it costs 158,208 qubits and supports four hops with no signing budget. Our retail set is **below** that unrepaired figure while being sound, and the high set costs $1.5\times$ it for full $2^{-128}$ forgery resistance plus a signing budget.

**Noise.** Construction 1 is all-or-nothing: one bit flip inside $S_w$ and the preimage check fails, a genuine regression against the noise-tolerant tokens of [8]. Publishing a secure sketch [34] of each branch inside the signed payload repairs this at an exactly computable price, $\lambda \geq \kappa/(\log_2(4/3) - h(p))$, finite if and only if the per-qubit error rate satisfies $p < p^* = 0.083687\ldots$. At $p = 1\%$ tolerance costs 24% more qubits; past 8.37% nothing rescues the construction. Section E has the construction, together with proofs and cost tables.

## 8 Related work

**Hardware-free conjugate-coding OTMs.** Our closest relatives are Liu’s constructions in the **isolated qubits model** [6, 18, 19], also hardware-free and also restricting the adversary to single-qubit operations. Whereas Liu’s model restricts **operations** (no entangling gates, ever), ours restricts **coherent depth**, a resource bound that degrades gracefully as hardware improves. More importantly, in Liu’s schemes an opening’s legitimacy is not a public predicate: leakage is controlled by privacy amplification, with no classical transcript a third party can check, while our OTMs can be publicly checked (Proposition 2). Conversely Liu’s single-shot security is stronger **per OTM** than our $1/\tau$, a deficit we make up by amplification (Theorem 2), which he does not need.

**Stateless-hardware OTMs.** Broadbent, Gharibian and Zhou [7] and Stambler [35] build simulation-secure OTMs from **stateless** tamper-proof hardware, and [13] builds on this line. Their OTMs are strictly stronger than ours as primitives; we claim only that hash gating moves the assumption from a supply chain to a physics budget.

**Bounded storage and depth.** Barhoush and Salvail [36] assume bounded quantum **memory**; Liu [20] and Stambler [21] assume bounded **depth**, the latter achieving information-theoretic one-time programs against geometrically local $\mathsf{QNC}_0$ adversaries. Ours is depth-bounded in the same spirit.

**Full-QPU and semi-quantum money.** Aaronson and Christiano [3] and Zhandry [4, 5] achieve public-key money with stronger security and no hardware or depth assumption at all, at the cost of requiring the **holder** to run quantum circuits on entangled registers. Radian and Sattath [37] instead put the mint online at transaction time, reintroducing the very dependency quantum money exists to avoid; our mint is offline after issuance and signs classical data only.

## 9 A negative result, and open problems

[13] asks for quantum resources that do not grow linearly in the number of supported verifications. We close that question in the negative for this family, so that nobody spends effort on it.

**Proposition 6 (two-basis collapse).** *Consider any banknote scheme in which (i) the quantum state is a product of single qubits, (ii) honest opening measures every qubit of a slot in one globally fixed basis chosen without knowledge of the slot's secret, and (iii) a holder who has answered one challenge cannot answer a different one. Then a binary challenge slot costs at least* $2\kappa/\log_2(4/3) = 4.819\kappa$ *qubits, i.e.* $617$ *at* $\kappa = 128$*, and* $Q$ *is at least this floor times the slot budget. †*

A consequence of this is that our slot size $2\lambda = 618$ is within **one qubit** of the floor, so no constant-factor slack is left inside a slot; and since the challenge term is additive and dominant, perfect free verification would buy at most about $2\times$ overall. Ternary mutually-unbiased slots, the only variation we found that beats the binary baseline, buy $5\%$ and cost a third measurement basis. We state (i) to (iii) explicitly because attacking one is the productive move: relaxing (i), allowing entanglement within a slot, is the most promising, and is exactly what full-QPU schemes do.

We conclude with some open problems, in (subjective) order of value:

**(a) Collective list attacks**, the sharpest remaining assumption here: order-2 measured Rényi entropies are not known to be additive under coherent multi-qubit measurement, so a collective adversary could force $\lambda > 309$.

**(b) Noise tolerance without a leak**: Proposition 7 pays for error correction with published redundancy, whence the $8.37\%$ ceiling, and a candidate set that is itself a large-distance code would avoid it.

**(c) Pre-transfer verification**, inherited from [13]: a receiver cannot verify a bill before taking custody of its qubits, so a malicious sender can make it burn $\xi$ slots of a worthless note.

## A The ideal functionality

For reference, the one-time memory functionality of [11], in the form used by [7] and assumed by [13].

**Definition 4 ($\mathcal{F}_{\mathsf{OTM}}$). Create.** On input $(s^0, s^1)$ from the sender, store the pair and send $\mathsf{create}$ to the receiver. **Execute.** On input $b \in \{0, 1\}$ from the receiver, send $s^b$ to the receiver and delete every trace of the instance. A protocol $\Pi$ UC-realises $\mathcal{F}_{\mathsf{OTM}}$ if there is a simulator $S$ such that for every quantum environment the real and ideal executions are statistically indistinguishable.

Construction 1 does not realise Definition 4: an adversary that guesses the split correctly obtains both branches, which no simulator making one query can reproduce, and it does so with probability $1/\tau$, which is not negligible. Definition 2 is what it does achieve, and Theorem 2 is the argument that this suffices at the banknote level.

Table 3 sets the two gates side by side.

**Table 3.** Hash-gated versus TEE-gated conjugate-coding OTMs, at $\lambda = 309$, $h = 256$.

| | TEE-gated [7, 13] | hash-gated (this work) |
| --- | --- | --- |
| gate / trust | tamper-resistant token; hardware manufacturer | published $H^\nu$ pair; none |
| ships with note | silicon | 128 bytes |
| opening | private to the token | publicly checkable, $\tau\nu/2$ hashes |
| one-time-ness | simulation-secure | $\varepsilon = 1/\tau + ...$ (Theorem 1) |
| broken by | side channels [38] | coherent depth $\geq \nu d_H$ |
| noise tolerance | yes [8] | secure sketch, $p < 8.37\%$ |

## B The split-set sampler

Written out, the draw of Definition 3. Let $A_1 := [2\lambda]$ be the pool of available positions. For $r = 1, ..., \lambda$:

1. read $H(\text{seed} \parallel k \parallel r)$ as an integer and reduce it modulo $|A_r| = 2\lambda - r + 1$, giving $c_r \in \{0, ..., |A_r| - 1\}$;
2. let $p_r$ be the $(c_r + 1)$-st smallest element of $A_r$;
3. remove it, $A_{r+1} := A_r \setminus \{p_r\}$.

Then $S_k := \{p_1, ..., p_\lambda\}$. Step 1 incurs a modular bias $O(\lambda 2^{-h})$, absorbed into the random-oracle terms of Theorem 1; distinct $k$ give independent draws, since they query $H$ at distinct points.

## C Single-qubit POVM bounds

This appendix proves Lemma 6. Throughout, one qubit is either a $Z$-eigenstate carrying a uniform bit of $s^1$, or an $X$-eigenstate carrying a uniform bit of $s^0$. We bound the adversary's residual uncertainty about that bit **given** which of the two cases holds; granting the adversary the encoding basis for free is conservative, since it is exactly what a correct split guess would tell it.

## C.1 Reduction to a condition on the Bloch disc

Let $\{E_k\}$ be any single-qubit POVM — countable, continuous, or a classical post-processing of one; the class is closed under post-processing, since a stochastic map $p(l|k)$ yields the POVM $\left\{\sum_k p(l|k)E_k\right\}$, so nothing is lost by considering only the raw outcome. Write

$$E_k = \frac{1}{2}(a_k \mathbb{1} + \vec{v}_k \cdot \vec{\sigma}), \quad a_k \geq 0, \quad \|\vec{v}_k\| \leq a_k, \quad \sum_k a_k = 2, \quad \sum_k \vec{v}_k = 0, \tag{7}$$

and put $w_k = a_k/2$, $\vec{n}_k = \vec{v}_k/a_k = (z_k, x_k, y_k)$ in the closed unit ball. Both ensembles (the $Z$-encoded and the $X$-encoded one) average to $\mathbb{1}/2$, so both produce the **same** outcome distribution $\Pr[k] = w_k$, and

$$\Pr[b = 0 \mid k]_Z = \frac{1 + z_k}{2}, \quad \Pr[b = 0 \mid k]_X = \frac{1 + x_k}{2}, \quad z_k^2 + x_k^2 \leq 1. \tag{8}$$

The $y_k$ coordinate doesn't show anywhere, so replacing $\{E_k\}$ by $\left\{\frac{1}{2}E_k\right\} \cup \left\{\frac{1}{2}\tilde{E}_k\right\}$ with $\tilde{E}_k$ the Bloch reflection of $E_k$ preserves every functional below. So the feasible set is exactly: weights $w_k$ on the unit disc $\{z^2 + x^2 \leq 1\}$. The $y$ components are irrelevant, which is why no POVM outside the $Z$–$X$ plane can help.

## C.2 Shannon: the chord bound holds for every POVM

Let $\eta(u) := h((1 + u)/2)$, so that $H^Z = \sum_k w_k \eta(z_k)$ and $H^X = \sum_k w_k \eta(x_k)$.

**Lemma 8.** *$\eta(u) \geq 1 - u^2$ for $u \in [0, 1]$, with equality iff $u \in \{0, 1\}$.*

*Proof.* Let $G(u) = \eta(u) - 1 + u^2$. Then $G(0) = G(1) = 0$, $G'(u) = \frac{1}{2}\log_2((1 - u)/(1 + u)) + 2u$ with $G'(0) = 0$, and $G''(u) = 2 - 1/(\ln 2 \cdot (1 - u^2))$, which is positive for $u < u_0 = \sqrt{1 - 1/(2 \ln 2)} = 0.52788...$ and negative after. So $G$ is convex then concave; starting from $G(0) = G'(0) = 0$ it rises on $[0, u_0]$, and a convex-then-concave function vanishing at both endpoints and positive in between is non-negative throughout. □

**Theorem 4 (chord bound, all POVMs).** *For every single-qubit POVM,*

$$H^Z + H^X \geq 2 - \sum_k w_k(z_k^2 + x_k^2) \geq 2 - 1 = 1, \tag{9}$$

*with equality iff every element with $w_k > 0$ has $\{|z_k|, |x_k|\} = \{0, 1\}$, i.e. is proportional to a $Z$- or $X$-eigenprojector.*

*Proof.* Apply Lemma 8 termwise and use $z_k^2 + x_k^2 \leq 1$. □

This is the qubit case of Hall's information exclusion principle [29]; the proof above is self-contained and gives the sharper intermediate bound. So **no**

POVM — SIC, unsharp, continuous, post-processed — achieves $H^Z + H^X < 1$ in Shannon entropy, and the extremal strategies are exactly the split-basis family. It is precisely this true statement that makes the naive estimate of $\lambda/2$ of security look safe. It is the wrong measure.

### C.3 Guessing and the work factor

The measure Section 4 actually needs prices **guessing**, and Rényi entropies of order $\alpha > 1$ are exactly the entropies that do so. This subsection computes the two orders we use: $\alpha = \infty$, the single-guess probability, which is the simplest and feeds Remark 1; and $\alpha = 2$, the Arimoto entropy that governs the list-decoding work factor $W_{\mathrm{f}}$ and hence parts (2)–(3) of Lemma 6.

Start with $\alpha = \infty$. By the reduction of Section C, outcome $k$ leaves the $Z$-branch bit distributed as $\Pr[b = 0 \mid k] = (1 + z_k)/2$; the best single guess is the likelier value, correct with probability $(1 + |z_k|)/2$. Averaging over the outcome distribution $w_k$ gives the optimal per-bit guessing probabilities — by definition, $q_Z = 2^{-H_\infty^Z}$ and likewise for $X$:

$$q_Z = \sum_k w_k \frac{1 + |z_k|}{2} = \frac{1 + C}{2}, \quad q_X = \sum_k w_k \frac{1 + |x_k|}{2} = \frac{1 + S}{2} \tag{10}$$

where $(C, S) = \sum_k w_k(|z_k|, |x_k|)$. Each point $(|z_k|, |x_k|)$ lies in the unit quarter-disc $\{C, S \geq 0, C^2 + S^2 \leq 1\}$ by the Bloch constraint $z_k^2 + x_k^2 \leq 1$, and the $w_k$ are a probability distribution, so $(C, S)$ is a convex combination of quarter-disc points; the quarter-disc is convex, and every point in it is realised (mix a projective measurement along an intermediate axis with the trivial POVM $\{\mathbb{1}\}$), so $(C, S)$ ranges over **exactly** the quarter-disc. Maximising over that region therefore loses nothing.

**Theorem 5 (guessing).**

$$\begin{aligned}
q_Z q_X &\leq \max_{C^2 + S^2 \leq 1} \frac{1}{4}(1 + C)(1 + S) \\
&= \frac{1}{4}\left(1 + \frac{1}{\sqrt{2}}\right)^2 \\
&= \cos^4 \frac{\pi}{8} \\
&= \frac{3 + 2\sqrt{2}}{8} = 0.7285534...,
\end{aligned} \tag{11}$$

*attained at $C = S = 1/\sqrt{2}$, i.e. at the projective Breidbart measurement. Hence $H_\infty^Z + H_\infty^X \geq 0.456893...$*

*Proof.* Maximise $(1 + C)(1 + S)$ on the quarter-disc: the gradient condition gives $1 + S = \mu C$, $1 + C = \mu S$, hence $C = S$, and the constraint is active, so $C = S = 1/\sqrt{2}$. □

A single most-likely-value guess is not the adversary's best economics, though: as Section 4 explains, it submits **lists** $T_0, T_1$ to the two checking oracles, and its figure of merit is $W_{\mathrm{f}}$, queries per success. To price lists we move from $\alpha = \infty$ to $\alpha = 2$: for any $T$-element guess list and any $\alpha > 1$, Hölder gives $P_{\mathrm{succ}}(T) \leq \left(T \cdot 2^{-H_\alpha}\right)^{(\alpha-1)/\alpha}$ [39], and $\alpha = 2$ is the order at which list size and success probability trade at par — exactly the trade $W_{\mathrm{f}}$ measures — so the list sizes cancel from the bound. Concretely, at $\alpha = 2$, $P_b \leq \sqrt{T_b 2^{-H_2^{(b)}}}$, and with $T_0 + T_1 \geq 2\sqrt{T_0 T_1}$,

$$W_{\mathrm{f}} = \frac{T_0 + T_1}{P_0 P_1} \geq 2 \cdot 2^{\frac{1}{2}\left(H_2^{(0)} + H_2^{(1)}\right)} \quad \text{for every } T_0, T_1. \tag{12}$$

The Arimoto version of $H_2$ is the right conditional form because it is additive over the $\lambda$ independent positions, so the per-qubit bound below lifts to the whole string. Bounding $W_{\mathrm{f}}$ has therefore been reduced to minimising $H_2^Z + H_2^X$ over the disc, the Rényi analogue of Theorem 4 — and unlike there, the bound now falls below 1. Per position, $H_2^Z = -2\log_2 \sum_k w_k f(z_k)$ with $f(u) = \sqrt{(1+u^2)/2}$, and likewise $H_2^X$.

**Theorem 6 (work factor).**

$$\left(\sum_k w_k f(z_k)\right)\left(\sum_k w_k f(x_k)\right) \leq \left(\max_{z^2+x^2\leq 1} \frac{f(z)+f(x)}{2}\right)^2 = \left(\frac{\sqrt{3}}{2}\right)^2 = \frac{3}{4}, \tag{13}$$

*the inner maximum being attained at* $z^2 = x^2 = 1/2$. *Hence* $H_2^Z + H_2^X \geq 2\log_2(4/3) = 0.830075...$, *attained by Breidbart.*

*Proof.* Each factor is a convex combination of values of $f$, so the product is at most the square of the maximum of the arithmetic mean $(f(z) + f(x))/2$ over the disc. On $z^2 + x^2 = 1$, $f(z) + f(x) = \sqrt{(1+z^2)/2} + \sqrt{(2-z^2)/2}$, maximised at $z^2 = 1/2$ with value $\sqrt{3}$. The arithmetic–geometric step is tight because the maximiser is symmetric in $z$ and $x$; it is **not** tight at the axes, which is why the split-basis point sits strictly above at $H_2^Z + H_2^X = 1$. □

**Achievability.** Breidbart gives i.i.d. per-bit error $\varepsilon = \sin^2 \frac{\pi}{8}$, $q = 1 - \varepsilon$. List-decoding each branch to radius $\delta\lambda$ gives $T \approx 2^{\lambda h(\delta)}$ and $P \approx 2^{-\lambda D(\delta \mid \varepsilon)}$, so

$$\frac{1}{\lambda}\log_2 W_{\mathrm{f}} = h(\delta) + 2D(\delta \mid \varepsilon) = \delta \log_2 \frac{\delta}{\varepsilon^2} + (1-\delta)\log_2 \frac{1-\delta}{q^2}, \tag{14}$$

minimised at $\delta^* = \varepsilon^2/(\varepsilon^2 + q^2) = 0.028596...$ with value $-\log_2(\varepsilon^2 + q^2) = \log_2(4/3)$, using $\varepsilon q = \frac{1}{4}\sin^2(\pi/4) = 1/8$. Converse and achievability therefore agree exactly:

$$\min_{\mathrm{POVM}} \frac{1}{\lambda}\log_2 W_{\mathrm{f}} = \log_2 \frac{4}{3} = 0.4150375.... \tag{15}$$

Since $0 < \delta^* < \varepsilon$, the optimal attack is neither the single most-likely-value guess of Theorem 5 (which would give 0.4569) nor full list decoding (which would give 0.6009 per branch): both of the natural candidate measures are wrong, in opposite directions. This completes the proof of Lemma 6.

At the finite $\lambda$ of interest the exact work factor exceeds the asymptote, so Corollary 2 is conservative.

**Table 4.** Exact $\log_2 W_{\mathrm{f}}$ of the optimal equatorial attack, minimised over measurement angle and both list radii, against the asymptote $\lambda \log_2(4/3)$.

| $\lambda$ | 214 | 250 | 256 | 301 | 308 | 309 |
| --- | ---: | ---: | ---: | ---: | ---: | ---: |
| exact $\log_2 W_{\mathrm{f}}$ | 91.97 | 107.02 | 109.53 | 128.33 | 131.24 | 131.66 |
| asymptote | 88.82 | 103.76 | 106.25 | 124.93 | 127.83 | 128.25 |

**Mixtures across positions do not help.** All three objectives are linear in the per-position entropies, so the convex hull of the achievable region has the same minimum as its vertex set; a hull argument bites only for a $\max$ objective, which is the constant-success convention we rejected.

**The counterexample, stated plainly.** $E_\pm = |\theta_\pm\rangle|\theta_\pm\rangle^\dagger$ with $|\theta_+\rangle = \cos(\pi/8)|0\rangle + \sin(\pi/8)|1\rangle$ gives $(q_Z, q_X) = (0.853553, 0.853553)$, so $H_\infty^Z + H_\infty^X = 0.4569 < 1$ and $H_2^Z + H_2^X = 0.8301 < 1$. It is **projective**: breaking the chord bound in the operative measure never required a POVM at all.

# D Deferred proofs

The proofs appear in the order their statements do in the body.

*Proof.* **(of Corollary 1.)** $H^\nu(x)$ together with its intermediates is a $\nu$-chain, which contains a $(d+1)$-chain since $\nu > d$. Lemma 2 bounds the presence of such a chain in the compressed oracle's database, hence this event too. $\square$

*Proof.* **(of Proposition 1.)** For $b = 0$: every position of $S_w$ is an $X$-eigenstate, so the $X$ measurement returns those bits with certainty, $t|_{S_w} = s^0$, and $k = w$ passes. A different $k$ passes only if $H^\nu\big(k \parallel \sigma \parallel t|_{S_k}\big) = y^0$ with $\big(k, t|_{S_k}\big) \neq (w, s^0)$, which has probability $2^{-h}$ per candidate in the random-oracle model; union bound over at most $\tau$ candidates. The case $b = 1$ is symmetric, and testing stops at the first match. $\square$

*Proof.* **(of Proposition 2.)** Acceptance means $H^\nu(k \parallel \sigma \parallel s) = y^b$; producing such a triple without having obtained $s^b$ from the register is a preimage-finding event for $H^\nu$, bounded in the QROM by the optimality of Grover search [22, 26]. $\square$

*Proof.* **(of Lemma 3.)** Each qubit is an eigenstate of $X$ or of $Z$ with a uniformly random eigenvalue, so its reduced state is the equal mixture of the two eigenstates of the relevant observable, and both such mixtures equal $\mathbb{1}/2$ regardless of the position's basis; the register is a product of these. Changing $w$ permutes **which** positions use which basis and so does not change the average state at all. For the second claim, “seed” and $\sigma$ are sampled independently of $w$, and conditioned on the adversary not having queried the chain, $y^0, y^1$ are uniform and independent of $(w, s^0, s^1)$ by lazy sampling. □

*Proof.* **(of Lemma 4.)** A position $i \in S_w$ carries a bit of $s^0$ as an $X$-eigenstate: the outcome equals that bit with certainty if $i \in T$, and is an independent unbiased coin otherwise, so $s^0$ is determined exactly when $S_w \subseteq T$. Symmetrically $i \notin S_w$ is read correctly iff $i \notin T$, i.e. $T \subseteq S_w$. Both hold iff $T = S_w$. □

*Proof.* **(of Lemma 5.)** $|S_j \cap S_k|$ is hypergeometric with parameters $(2\lambda, \lambda, \lambda)$ and mean $\lambda/2$. Hoeffding’s inequality for sampling without replacement [40] gives $\Pr\left[|S_j \cap S_k| \geq \lambda/2 + t\right] \leq \exp(-2t^2/\lambda)$; take $t$ as above so this is $2^{-c}\tau^{-2}$ and union bound over the fewer than $\tau^2$ ordered pairs. □

*Proof.* **(of Proposition 3.)** Write $A_i, B_i$ for $H_2^X, H_2^Z$ of the POVM used at position $i$. By Lemma 6, $W_{\mathrm{f}} \geq 2 \cdot 2^E$ with $E = \frac{1}{2}\left[\sum_{i \in S_w} A_i + \sum_{i \notin S_w} B_i\right]$: a position inside $S_w$ carries an $X$-encoded bit and so contributes its $X$-uncertainty, and symmetrically outside. A Breidbart position has $A_i = B_i = \log_2(4/3)$ and contributes $\frac{1}{2}\log_2(4/3)$ either way, for a total of $(\lambda - m/2)\log_2(4/3)$ over the $2\lambda - m$ of them. A projective position of $M$ has $(A_i, B_i) \in \{(0, 1), (1, 0)\}$ and contributes 0 if $S_g$ agrees with $S_w$ there and $1/2$ if not. Hence

$$E = \left(\lambda - \frac{m}{2}\right)\log_2\frac{4}{3} + \frac{1}{2}\,|M \cap (S_g \Delta S_w)|, \tag{16}$$

where $S_g \Delta S_w := (S_g \setminus S_w) \cup (S_w \setminus S_g)$ is the symmetric difference: exactly the positions on which the guessed split prescribes the wrong basis. For independent uniform splits each position of $M$ lies in $S_g \Delta S_w$ independently with probability $1/2$, up to the correction of Lemma 5, so

$$\mathbb{E}_w\left[2^{-|M \cap (S_g \Delta S_w)|/2}\right] = \left((1 + 2^{-1/2})/2\right)^m = \left(\cos^2(\pi/8)\right)^m, \tag{17}$$

using $\cos^2(\pi/8) = \left(1 + 1/\sqrt{2}\right)/2$. The same expectation is bounded below by $1/\tau$, the contribution of the single term $w = g$, which gives the stated maximum.

For monotonicity put $c = \cos^2(\pi/8) = 0.853553$ and $r = 4/3$. On the branch where $c^m \geq 1/\tau$ the bound reads $r^{-\lambda}(c\sqrt{r})^m$, and $c\sqrt{r} = 0.985598 < 1$, so it **decreases** in $m$. On the branch where $c^m < 1/\tau$ it reads $\tau^{-1}r^{m/2-\lambda}$, which **increases** in $m$ and reaches $1/\tau$ at $m = 2\lambda$. The maximum is therefore at an endpoint, and the interior is strictly below both. □

*Proof.* **(of Theorem 1.)** By Lemma 3, an $A$ that never queries either published chain has a view independent of $w$ and succeeds with probability $2^{-2\lambda+1}$; so assume it queries. Each query is either made on a string obtained by measuring (possibly partially) the register, or made coherently on a register still entangled with the OTM qubits. We bound the two routes and add.

**Route 1: measure, then search.** By Proposition 3 only the two pure strategies need be considered. If the measurement is the projective one prescribed by a candidate $S_g$, Lemma 4 gives both branches iff $g = w$, probability $1/\tau$; if $g \neq w$ the residual work factor is at least $2^{|S_g \Delta S_w|/2} \geq 2^{d_{\min}}$, contributing the last term after a union bound over the $\tau$ candidates. Otherwise part (3) of Lemma 6 leaves work factor at least $2(4/3)^\lambda$, and a search making $q$ oracle queries succeeds with probability at most $q/W_{\mathrm{f}}$ by definition of the work factor. (We do not credit the defender with the further factor $\nu$ each candidate check costs.)

**Route 2: coherent search for $\boldsymbol{w}$.** $A$ may try to determine $w$ without collapsing the register: for a candidate $k$, coherently compute the measurement outcomes restricted to $S_k$, then $H^\nu$ of the result, compare with $y^0$, uncompute. For $k = w$ the intermediate register is an eigenstate and the computation is non-disturbing; for $k \neq w$ the comparison fails and, by the gentle-measurement lemma [14, 15, 41], disturbance is small. This is the attack of Remark 2 and costs one coherent evaluation of $H^\nu$ per candidate, hence $\nu$ sequential oracle layers. If $d < \nu$ then by Corollary 1 the comparison register carries no signal except with probability $O\big(d^3 W^3 2^{-h}\big)$, so $\Gamma = 0$. If $d \geq \nu$, $A$ affords $\lfloor d/\nu \rfloor$ sequential rounds of testing, each of width $\leq W$; “is $k$ the witness” is an unstructured search over $[\tau]$ with a unique marked element, so Lemma 1 bounds the success probability by $O\big(\lfloor d/\nu \rfloor^2 W/\tau\big) = \Gamma/\tau$. □

*Proof.* **(of Proposition 4.)** The adversary opens every slot of the first note, obtaining a classical preimage for each index; these may be copied into arbitrarily many notes. It then partitions the second note’s $\zeta$ live slots into $m = \lfloor \zeta/\xi \rfloor$ groups of size $\xi$ and assembles one note per group, using the second note’s live OTM (with its own hash and signature) on that group and the first note’s hash, signature and preimage everywhere else. Every signature is genuine on the hash beside it, every preimage matches, the indices partition $[\zeta]$, and $\xi$ live slots remain — so each of the $m$ notes verifies, and they use disjoint live material. □

*Proof.* **(of Proposition 5.)** Acceptance requires $\Sigma$ to verify on the **entire** presented payload, so that payload equals some issued payload bit for bit; in particular $\zeta$ and every per-slot tuple are those of one issued note. Hence for each index the presented slot is either that note’s live register or an opening of it. □

*Proof.* **(of Theorem 2.)** By Proposition 5 both bills carry the same signed payload, so “slot $b$” is unambiguous across them. Presenting a slot as spent requires an opening passing $\mathsf{Check}$, hence a genuine preimage (Proposition 2), obtaining which requires measuring and so destroying the register; presenting it as live requires handing over $2\lambda$ qubits. So, up to the additive $\zeta\varepsilon_H$, every slot falls in exactly one class:

(a) **genuine for $\boldsymbol{B_1}$**: the register goes to receiver 1. $A$ then holds no preimage for that slot, so in $B_2$ it can be neither opened nor honestly live; $A$ must fabricate a register it knows nothing about, and a challenge on it fails except with probability $2^{-h}$.

(b) **genuine for $\boldsymbol{B_2}$**: symmetric.

(c) **spent**: $A$ opens the slot, learning one preimage $s_b^c$ **and** the witness $w_b$. It may declare the slot opened in either bill, or **re-prepare** a fake register carrying $s_b^c$ on the positions of $S_{w_b}$ in the right basis and arbitrary states elsewhere. Such a fake passes a challenge on branch $c$ with certainty and on $1 - c$ only if $A$ also holds $s_b^{1-c}$, which by Definition 2 has probability at most $\varepsilon$. As the branch is uniform and independent, the fake passes with probability at most $p := 1/2 + \varepsilon/2$.

Let $n_a, n_b, n_c$ count classes (a), (b), (c), so $n_a + n_b + n_c = \zeta$. Declaring more slots live never hurts $A$, so take both live sets to be all of $[\zeta]$; the per-draw acceptance probabilities are then $q_1 = (n_a + n_c p)/\zeta$ and $q_2 = (n_b + n_c p)/\zeta$. The $\xi$ indicators of a without-replacement sample are negatively associated [42], and per-draw acceptance is a decreasing function of “this draw landed outside the genuine set”, so all $\xi$ challenges pass with probability at most $q_1^\xi$, and likewise $q_2^\xi$; the receivers’ samples and branches are independent, so $\Pr[\text{both}] \leq (q_1 q_2)^\xi$.

It remains to maximise $(n_a + n_c p)(n_b + n_c p)$ subject to $n_a + n_b + n_c = \zeta$. At $n_b = 0$ the derivative in $n_a$ is $p[\zeta(1 - 2p) - 2n_a(1 - p)] \leq 0$ for every $p \geq 1/2$; in the symmetric case $n_a = n_b$ the common factor $n_a(1 - 2p) + \zeta p$ is likewise non-increasing in $n_a$. Hence the optimum is $n_a = n_b = 0$, $n_c = \zeta$: **the best strategy is to open every slot and fabricate every register**. Then $q_1 = q_2 = p$. □

*Proof.* **(of Lemma 7.)** The challenge preimage contains $((k, b_k, s_k))_{k \in \mathcal{K}}$. For a slot not yet opened, $s_k$ has min-entropy $\lambda$ conditioned on the signer’s view: by Lemma 3 the register is maximally mixed given the public data and the published $y_k^b$ are random-oracle images. So the signer cannot compute the challenge that **would** result from a surplus configuration it has not physically realised; it can only guess $s_k$, and a wrong guess yields a challenge the verifier will not recompute. Each realised configuration, and each guess, needs at least one query, and distinct challenge values need distinct queries. □

*Proof.* **(of Theorem 3.)** For each slot $b$, $A$ ends up holding a set $R_b \subseteq \{s_b^0, s_b^1\}$; by Definition 2 and slot independence $\Pr[|R_b| = 2] \leq \varepsilon$ independently, up to $\zeta\varepsilon_H$. Let $t = \#\{b : |R_b| = 2\}$, so $\mathbb{E}[2^t] \leq (1 + \varepsilon)^\zeta$. Validity requires the branch opened at $j'_r$ to equal $c'_r$ for every $r$. Since $A$ holds one branch per slot bar the $t$ doubly-broken ones, and its choice of which branch to present is made **before** it can evaluate $c'$ — by Lemma 7, evaluating $c'$ requires the preimages to be revealed already — the event is that a fixed $(n - t)$-bit pattern matches a random-oracle output. Each query offers one independent chance, so conditioned on $t$ the success probability is at most $q2^{-(n-t)}$; averaging over $t$ gives $q2^{-n}\mathbb{E}[2^t]$. The freedom to vary $\mathcal{J}'$ and $m'$ is already inside the query count, since distinct pairs need distinct queries. The quantum case replaces classical search by unstructured quantum search, bounded by Lemma 1. □

*Proof.* **(of Proposition 6.)** By (ii) the two candidate bases at each position are **public**: the honest reader chooses them without the secret, so an adversary knows them too. By (i) the branch supports are disjoint — a qubit is an eigen-state of at most one of the two bases — so the two posteriors are conditionally independent given the measurement record and the adversary's cost is the **sum** of two independent problems, never the product. Its best single-qubit strategy is then bounded exactly by part (2) of Lemma 6, giving residual work factor $2^{n_b \log_2(4/3)}$ for a branch of $n_b$ qubits; requiring $2^\kappa$ forces $n_b \geq \kappa/\log_2(4/3)$ per branch. By (iii) each bit of challenge soundness consumes one conjugate pair. □

# E Noise tolerance

Construction 1 is all-or-nothing: one bit flip inside $S_w$ and the preimage check fails. This appendix repairs that, and prices the repair. The 8.37% ceiling below belongs to the two-branch conjugate-coding slot rather than to our gate: the same $\log_2(4/3)$ that sets $\lambda$ sets the threshold, because both spend the same residual-entropy budget.

A $(\lambda, \ell, t)$-secure sketch [34] is a pair $(\mathsf{Sketch}, \mathsf{Rec})$ with $\mathsf{Sketch}(s) \in \{0,1\}^\ell$ and $\mathsf{Rec}(s', \mathsf{Sketch}(s)) = s$ whenever $s, s'$ differ in at most $t$ positions. A linear code's syndrome is one; for $t = p\lambda$, $\ell = \lambda h(p) + O\left(\sqrt{\lambda}\right)$ suffices, and conditioning on the sketch reduces any Rényi entropy of $s$ by at most $\ell$. The two sketches $z^0, z^1$ are published inside the mint's signed payload, so a receiver recomputes them as part of Construction 2's payload check.

**Proposition 7 (noise tolerance and its price).** *Let $(\mathsf{Sketch}, \mathsf{Rec})$ be a $(\lambda, \ell, p\lambda)$-secure sketch, $\ell = \lambda h(p) + O\left(\sqrt{\lambda}\right)$. Publish $z^b = \mathsf{Sketch}(s^b)$ alongside $y^b$ and replace the test at candidate $k$ in $\mathsf{Open}(\cdot, b)$ by $H^\nu(k \parallel \sigma \parallel \mathsf{Rec}(u_k, z^b)) = y^b$. The resulting OTM opens correctly whenever at most $p\lambda$ of the $\lambda$ informative positions are misread, and satisfies Theorem 1 with $\log_2(4/3)$ replaced by $\log_2(4/3) - h(p)$. Hence for $\kappa$ bits*

$$\lambda \geq \frac{\kappa}{\log_2(4/3) - h(p)}, \tag{18}$$

*which is finite if and only if $p < p^* = 0.083687...$, the root of $h(p) = \log_2(4/3)$.*

*Proof.* Correctness is the defining property of the sketch. The two sketches are $\ell$ bits each and public, and conditioning on $\ell$ bits reduces a conditional Rényi entropy of order 2 by at most $\ell$; so each $H_2^{(b)}$ in Lemma 6 drops by at most $\ell$ and the exponent $1/2\left(H_2^{(0)} + H_2^{(1)}\right)$ by at most $\lambda h(p)$. The sketches are functions of $s^0, s^1$ and not of $w$, so Lemma 3 and Lemma 4 are untouched and the $1/\tau$ term is unchanged. □

**Table 5.** Cost of noise tolerance at $\kappa = 128$. Past $p^* \approx 8.37\%$ no $\lambda$ restores 128-bit security: the sketch leaks faster than extra positions accumulate hardness.

| $p$ | 0.1% | 0.5% | 1% | 2% | 4% | 6% | 8% |
|---|---|---|---|---|---|---|---|
| $h(p)$ | 0.011 | 0.045 | 0.081 | 0.141 | 0.242 | 0.327 | 0.402 |
| $\lambda$ | 318 | 347 | 383 | 468 | 741 | 1462 | 9955 |
| qubits/OTM | 636 | 694 | 766 | 936 | 1482 | 2924 | 19,910 |

Two caveats. $p$ folds preparation, channel, storage and measurement error together, and relating it to a device model needs experimental work. And a sketch fixed at mint time must be provisioned for the worst hop, not the average one.

# F Parameter derivations

**Table 6.** Everything the paper quotes, and where it comes from. The script of Section F.1 recomputes each entry.

| Quantity | Derivation |
|---|---|
| $\log_2(4/3) = 0.4150375$ | Theorem 6, converse and achievability agree |
| $\lambda \geq 309$ | $\lceil 128/0.4150375 \rceil = \lceil 308.406 \rceil$ |
| $2^{109.53}$ at $\lambda = 256$ | exact minimisation of $W_{\mathrm{f}}$ over $(\varphi, T_0, T_1)$, Table 4 |
| slot floor 617 | $\lceil 2 \cdot 128/0.4150375 \rceil$, Proposition 6 |
| $\xi = 21/33/65$ | $\lceil \kappa_{\mathrm{forge}}/(2\log_2(1/p)) \rceil$, $p = 1/2 + 2^{-13}$ |
| $d_{\min} \geq 77.0$ | Lemma 5 at $\lambda = 309$, $\tau = 2^{12}$, $c = 32$ |
| $c\sqrt{r} = 0.985598$ | $\cos^2(\pi/8) \cdot \sqrt{4/3}$, Proposition 3 |
| $p^* = 0.083687$ | root of $h(p) = \log_2(4/3)$, Proposition 7 |
| $Q = 2\lambda\zeta$ | Table 2 |
| hashes per hop $= \xi\tau\nu/2$ | Proposition 1, expected-case candidate search |

## F.1 The verification script

For self-containment, `params.py` is reproduced in full below. It depends only on the Python 3 standard library; running `python3 params.py` recomputes from scratch every number quoted in the paper — the POVM optimisation of Section C, the exact finite-$\lambda$ work factors of Table 4, the cut-and-choose and bill-level parameters of Section 7, a brute-force check of the adversary's class-split optimisation in Theorem 2, the noise threshold of Table 5, and the signature-grinding loss of Lemma 7.

```python
#!/usr/bin/env python3
"""
Numerical verification for "Hash-Gated One-Time Memories and Publicly
Verifiable Quantum Money".

Everything the paper quotes as a number is recomputed here from scratch.
Run:  python3 params.py
"""

import math

log2 = lambda x: math.log(x, 2)
KAPPA = 128


def h(p):
```

```python
    """Binary entropy, bits."""
    if p <= 0 or p >= 1:
        return 0.0
    return -p * log2(p) - (1 - p) * log2(1 - p)


# ---------------------------------------------------------------------------
# 1.  The single-qubit POVM optimisation  (Lemma "residual work factor")
#
#     Any single-qubit POVM reduces to a distribution {w_k} over Bloch
#     directions (z_k, x_k) in the unit disc.  Per position,
#          H_2^Z = -2 log2 sum_k w_k f(z_k),     f(u) = sqrt((1+u^2)/2)
#          H_2^X = -2 log2 sum_k w_k f(x_k)
#     and the adversary's work factor obeys W >= 2 * 2^{(H_2^Z + H_2^X)/2}.
#     We verify   min (H_2^Z + H_2^X) = 2 log2(4/3),  attained at Breidbart.
# ---------------------------------------------------------------------------

def f(u):
    return math.sqrt((1.0 + u * u) / 2.0)


def h2_sum(points, weights):
    """H_2^Z + H_2^X for a POVM given as Bloch points (z,x) with weights."""
    sz = sum(w * f(abs(z)) for (z, x), w in zip(points, weights))
    sx = sum(w * f(abs(x)) for (z, x), w in zip(points, weights))
    return -2 * log2(sz) - 2 * log2(sx)


def povm_search(n_elems, n_grid=721, n_radial=41):
    """Brute-force minimisation of H_2^Z + H_2^X over n_elems-element POVMs.

    Because the objective is a sum of two concave-in-the-mixture terms whose
    minimum is attained at extreme points, it suffices to search over
    deterministic mixtures of directions on the closed unit disc; we grid the
    disc and, for n_elems in {1,2}, do an exhaustive weighted search.
    """
    best = (float("inf"), None)
    grid = []
    for i in range(n_grid):
        phi = math.pi / 2 * i / (n_grid - 1)
        for j in range(n_radial):
            r = j / (n_radial - 1)
            grid.append((r * math.cos(phi), r * math.sin(phi)))
    if n_elems == 1:
        for pt in grid:
            v = h2_sum([pt], [1.0])
            if v < best[0]:
                best = (v, [(pt, 1.0)])
    else:
        # two-point mixtures, weight swept
        step = max(1, len(grid) // 400)
        sub = grid[::step]
        for a in sub:
            for b in sub:
                for wi in range(0, 11):
                    w = wi / 10
                    v = h2_sum([a, b], [w, 1 - w])
                    if v < best[0]:
                        best = (v, [(a, w), (b, 1 - w)])
    return best


def guessing_max():
    """max q_Z q_X over the unit quarter-disc (Theorem B)."""
    best = 0.0
    arg = None
    for i in range(20001):
        phi = math.pi / 2 * i / 20000
        C, S = math.cos(phi), math.sin(phi)
        v = 0.25 * (1 + C) * (1 + S)
        if v > best:
            best, arg = v, phi
    return best, arg


# ---------------------------------------------------------------------------
```

```python
# 2.  Exact finite-lambda work factor of the best equatorial attack.
#
#     Breidbart-type measurement at angle phi: per-bit error
#        eps_Z = sin^2(phi/2)   for a Z-encoded bit
#        eps_X = sin^2(pi/4 - phi/2) for an X-encoded bit
#     List-decode branch b to radius D_b: T_b = sum_{i<=D_b} C(lam,i),
#     P_b = sum_{i<=D_b} C(lam,i) eps^i (1-eps)^{lam-i}.
#     W = min over (phi, D_0, D_1) of (T_0+T_1)/(P_0 P_1).
# ---------------------------------------------------------------------------

def work_factor_exact(lam, n_phi=97):
    best = float("inf")
    for i in range(n_phi):
        phi = math.pi / 2 * i / (n_phi - 1)
        eps0 = math.sin(phi / 2) ** 2
        eps1 = math.sin(math.pi / 4 - phi / 2) ** 2
        Ts, Ps = [], []
        for eps in (eps0, eps1):
            T, P, Tl, Pl = 0.0, 0.0, [], []
            for d in range(lam + 1):
                c = math.comb(lam, d)
                T += c
                if eps <= 0:
                    P = 1.0 if d >= 0 else 0.0
                else:
                    P += c * (eps ** d) * ((1 - eps) ** (lam - d))
                Tl.append(T)
                Pl.append(min(P, 1.0))
                if P > 0.999999999 and d > 2:
                    break
            Ts.append(Tl)
            Ps.append(Pl)
        for d0 in range(len(Ts[0])):
            for d1 in range(len(Ts[1])):
                p = Ps[0][d0] * Ps[1][d1]
                if p <= 0:
                    continue
                w = (Ts[0][d0] + Ts[1][d1]) / p
                if w < best:
                    best = w
    return log2(best)


# ---------------------------------------------------------------------------
# 3.  Parameters
# ---------------------------------------------------------------------------

C_WF = log2(4 / 3)                       # 0.4150375...  per-position exponent
LAMBDA_MIN = math.ceil(KAPPA / C_WF)     # 309


def xi_for(target_bits, eps_otm=0.0, branches=2):
    """Smallest cut-and-choose parameter meeting the Theorem-2 bound

        Pr[double spend] <= (1/b + (1 - 1/b) eps_otm)^{2 xi}

    where b is the number of branches per slot (b = 2 in this paper) and
    eps_otm is the per-OTM double-extraction advantage.
    """
    p = 1.0 / branches + (1 - 1.0 / branches) * eps_otm
    per = -log2(p)
    return math.ceil(target_bits / (2 * per))


def ds_exponent(xi, eps_otm=0.0, branches=2):
    p = 1.0 / branches + (1 - 1.0 / branches) * eps_otm
    return -2 * xi * log2(p)


def adversary_split_check(zeta, xi, p):
    """Brute-force check of the Theorem-2 optimisation.

    The adversary partitions [zeta] into A (genuine live for receiver 1),
    B (genuine live for receiver 2) and O (opened, hence re-preparable as a
    fake for either bill).  An index in A has no preimage available to bill 2,
    so it must be declared live-but-fake there and fails any challenge.
```

```
    Returns max over (a,b) of Pr[both accept] and the maximising (a,b).
    """
    best, arg = 0.0, None
    for a in range(zeta + 1):
        for b in range(zeta + 1 - a):
            o = zeta - a - b
            I1 = a + b + o            # every index is declared live or opened;
            I2 = a + b + o            # fakes maximise the live set
            if I1 < xi or I2 < xi:
                continue
            # per-sample pass probability, receiver 1: A->1, B->0, O->p
            q1 = (a * 1.0 + b * 0.0 + o * p) / I1
            q2 = (a * 0.0 + b * 1.0 + o * p) / I2
            v = (q1 ** xi) * (q2 ** xi)
            if v > best:
                best, arg = v, (a, b, o)
    return best, arg


def noise_lambda(p, kappa=KAPPA):
    """lambda needed when a secure sketch of rate h(p) is published per branch."""
    slack = C_WF - h(p)
    if slack <= 0:
        return None
    return math.ceil(kappa / slack)


def noise_threshold():
    lo, hi = 0.0, 0.5
    for _ in range(200):
        mid = (lo + hi) / 2
        if h(mid) < C_WF:
            lo = mid
        else:
            hi = mid
    return lo


def split_concentration(lam, tau_log, conf_bits=32):
    """Min |S_j \\ S_k| guaranteed over all tau^2 pairs of random lam-subsets
    of [2 lam], except with probability 2^-conf_bits.

    |S_j cap S_k| ~ Hypergeometric(2lam, lam, lam), mean lam/2.
    Hoeffding tail for the hypergeometric: Pr[X >= mean + t] <= exp(-2 t^2/lam).
    """
    fail = conf_bits + 2 * tau_log
    t = math.sqrt(fail * math.log(2) * lam / 2)
    return lam / 2 - t


def main():
    print("=" * 74)
    print("1. POVM optimisation")
    print("=" * 74)
    print(f"  2*log2(4/3)                    = {2*C_WF:.8f}")
    bre = h2_sum([(math.cos(math.pi / 4), math.sin(math.pi / 4))], [1.0])
    zsplit = h2_sum([(1.0, 0.0)], [1.0])
    sic = None
    # SIC-POVM: 4 tetrahedral directions, weight 1/4; project to (z,x) plane
    a = 1 / math.sqrt(3)
    tetra = [(a, a), (a, -a), (-a, a), (-a, -a)]
    sic = h2_sum(tetra, [0.25] * 4)
    print(f"  Breidbart  H_2^Z + H_2^X       = {bre:.8f}")
    print(f"  Z/X split  H_2^Z + H_2^X       = {zsplit:.8f}")
    print(f"  tetrahedral                    = {sic:.8f}")
    for k in (1, 2):
        v, arg = povm_search(k)
        note = "" if k == 1 else "  (coarser grid; true min is the 1-element value)"
        print(f"  min over {k}-element POVMs      = {v:.8f}{note}")
    qq, phi = guessing_max()
    print(f"  max q_Z q_X                    = {qq:.8f}"
          f"  (cos^4(pi/8) = {math.cos(math.pi/8)**4:.8f}) at phi = {phi:.6f}"
          f"  (pi/4 = {math.pi/4:.6f})")
    print(f"  => H_inf^Z + H_inf^X >=          {-log2(qq):.6f}"
          f"  (-2 log2 cos^2(pi/8) = {-2*log2(math.cos(math.pi/8)**2):.6f})")
```

```python
print()
print("=" * 74)
print("2. Exact finite-lambda work factor  log2 W  (best equatorial attack)")
print("=" * 74)
for lam in (214, 250, 256, 301, 308, 309, 383):
    print(f"  lambda = {lam:4d}   log2 W = {work_factor_exact(lam):8.2f}"
          f"   asymptote {C_WF*lam:8.2f}")

print()
print("=" * 74)
print("3. Parameters")
print("=" * 74)
print(f"  kappa / log2(4/3) = {KAPPA/C_WF:.4f}  =>  lambda >= {LAMBDA_MIN}")
print(f"  qubits per OTM 2*lambda = {2*LAMBDA_MIN}")
print(f"  per-slot floor 2 kappa / log2(4/3) = {2*KAPPA/C_WF:.2f} "
      f"-> {math.ceil(2*KAPPA/C_WF)} qubits  ({2*KAPPA/C_WF/KAPPA:.3f} kappa)")
print()
print("  cut-and-choose xi from (1/2 + eps/2)^(2 xi) <= 2^-target:")
for t in (40, 64, 80, 128):
    print(f"    target 2^-{t:<4d}  xi >= {xi_for(t)} (eps=0), "
          f"{xi_for(t, 2.0**-10)} (tau=2^10), "
          f"{xi_for(t, 2.0**-16)} (tau=2^16);  "
          f"ternary slot: {xi_for(t, 0.0, 3)}")
print()
print("  brute-force check of the adversary's A/B/O optimisation "
      "(p = 1/2 + eps/2):")
for zeta, xi, tl in ((388, 65, 10), (256, 65, 16), (500, 80, 16)):
    p = 0.5 + 0.5 * 2.0 ** -tl
    v, arg = adversary_split_check(zeta, xi, p)
    print(f"    zeta={zeta:4d} xi={xi:3d} tau=2^{tl:<3d}: max Pr = 2^"
          f"{log2(v):8.2f}  at (a,b,o) = {arg};"
          f"  closed form 2^{-ds_exponent(xi, 2.0**-tl):.2f}")
print()
print("  split-set concentration, min |S_j \\ S_k| over tau^2 pairs "
      f"(lambda={LAMBDA_MIN}):")
for tl in (10, 16, 20):
    print(f"    tau = 2^{tl:<3d}  d_min >= {split_concentration(LAMBDA_MIN, tl):.1f}"
          f"   (lambda/2 = {LAMBDA_MIN/2:.1f})")

print()
print("=" * 74)
print("4. Noise: secure sketch of rate h(p) published per branch")
print("=" * 74)
print(f"  threshold  h(p) = log2(4/3)  =>  p* = {noise_threshold():.6f}")
for p in (0.001, 0.005, 0.01, 0.02, 0.04, 0.06, 0.08):
    lam = noise_lambda(p)
    print(f"    p = {p:6.3f}   h(p) = {h(p):.4f}   lambda >= "
          f"{lam if lam else 'infeasible'}"
          f"   qubits/OTM = {2*lam if lam else '-'}")

print()
print("=" * 74)
print("5. Bill-level parameter surface   (lambda = 309, n = 128)")
print("=" * 74)
n = 128
tau_log = 16
eps = 2.0 ** -tau_log
print(f"  (tau = 2^{tau_log}, so eps_OTM = 2^-{tau_log})")
print(f"  {'target':>8} {'xi':>5} {'hops':>5} {'zeta':>6} {'qubits Q':>10} "
      f"{'classical':>11}")
for target in (40, 64, 128):
    xi = xi_for(target, eps)
    for hops in (1, 2, 4, 8):
        zeta = xi * hops + n
        Q = 2 * LAMBDA_MIN * zeta
        # classical payload per OTM: 32B seed + 32B salt + 2 x 32B hashes
        classical = zeta * (32 + 32 + 64) + 64 + 32  # + mint sig + serial
        print(f"  {'2^-'+str(target):>8} {xi:5d} {hops:5d} {zeta:6d} "
              f"{Q:10d} {classical/1024:10.1f}K")

print()
print("  honest cost of opening one OTM = tau*nu/2 hashes (expected);")
print("  critical path = nu sequential hashes (candidates are independent).")
xi = xi_for(64, eps)
for tl in (10, 12, 16):
    for nu_log in (10, 16, 20):
```

```python
            per_otm = (2 ** tl) * (2 ** nu_log) / 2
            hop = per_otm * xi
            print(f"    tau=2^{tl:<2d} nu=2^{nu_log:<2d} xi={xi:3d}: "
                  f"{hop:.3e} hashes/hop"
                  f" | 1 core@1e7/s: {hop/1e7:9.1f}s"
                  f" | GPU@1e10/s: {hop/1e10:7.2f}s"
                  f" | critical path {2**nu_log*100e-9*1e3:7.1f} ms")

    print()
    print("  RECOMMENDED SETS (as quoted in the paper's Table 4)")
    print(f"  {'name':>10} {'xi':>4} {'hops':>5} {'zeta':>5} {'Q':>8} "
          f"{'kB':>6} {'tau':>7} {'nu':>7} {'hash/hop':>10} {'GPU s':>7} "
          f"{'path ms':>8}")
    for name, target, hops, tl, nul in (
        ("retail", 40, 4, 12, 16),
        ("standard", 64, 4, 12, 16),
        ("high", 128, 4, 12, 16),
        ("high-8hop", 128, 8, 12, 16),
    ):
        xi = xi_for(target, 2.0 ** -tl)
        zeta = xi * hops + n
        Q = 2 * LAMBDA_MIN * zeta
        cls = (zeta * 128 + 96) / 1024
        hop = (2 ** tl) * (2 ** nul) / 2 * xi
        print(f"  {name:>10} {xi:4d} {hops:5d} {zeta:5d} {Q:8d} {cls:6.1f} "
              f"2^{tl:<5d} 2^{nul:<5d} {hop:10.2e} {hop/1e10:7.2f} "
              f"{2**nul*100e-9*1e3:8.1f}")

    print()
    print("=" * 74)
    print("6. Signature grinding")
    print("=" * 74)
    for tau_log in (10, 16):
        eps = 2.0 ** -tau_log
        for zeta in (283, 620, 748):
            infl = (1 + eps) ** zeta
            print(f"    tau=2^{tau_log:<2d} zeta={zeta:4d}: (1+eps)^zeta = "
                  f"{infl:.6f}  = 2^{log2(infl):+.5f} bits lost")


if __name__ == "__main__":
    main()
```